\documentclass[twocolumn,prl,superscriptaddress]{revtex4-2}
\usepackage{graphicx}
\usepackage{amsmath,amssymb}
\usepackage{hyperref}

\def\ub{\bar{u}}
\def\vb{\bar{v}}

\def\Lop{\mathcal{L}_\ell}
\def\Phiil{{}^{(i)}\Phi_{\ell}}
\def\Sil{{}^{(i)}\mathcal{S}_{\ell}}
\def\Stwol{{}^{(2)}\mathcal{S}_{\ell}}
\def\Phires{\Phi_{2}^{(\mathrm{res})}}

\begin{document}

\title{Nonlinear gravitational tails of Minkowski spacetime: mimickers, spacetime formulae, and the curvature origin of second-order black hole tails}

\author{Andrzej Rostworowski}
\email{andrzej.rostworowski@uj.edu.pl}
\affiliation{Institute of Theoretical Physics, Jagiellonian University, ul. S. {\L}ojasiewicza 11, 30-348 Krak\'ow, Poland}

\begin{abstract}
Minkowski spacetime, the simplest solution of Einstein's equations, is the end state of gravitational dynamics without collapse and the far zone of any asymptotically flat black hole. For gravitational waves relaxing to it, we show that noncompact initial data produce exact tail mimickers; that tails obey spacetime formulae, whereas asymptotic rates, valid only for $t\gg r$ or retarded times much shorter than advanced ones, can mislead; and that the second-order source is the wave operator acting on a local function, so second-order tails cancel. Second-order black hole tails are thus curvature effects.
\end{abstract}

\maketitle

\emph{Introduction.}---Minkowski spacetime (MS) is the simplest solution of Einstein's equations and the generic end state of gravitational dynamics that does not form a black hole (BH), e.g., of gravitational waves below the threshold of collapse \cite{Abrahams:1993wa}. Its nonlinear stability has been established \cite{Christodoulou:1993uv, Lindblad:2004ue}, but how a dynamical spacetime actually settles down to MS at late times is much less understood: sharp late-time asymptotics have been derived rigorously mainly for model nonlinear wave equations \cite{luk2024latetimetailwaves, Luk:2025lty}. Linear waves on MS with compactly supported data obey Huygens' principle, so any late-time tail of the approach to MS is a nonlinear effect \cite{Gundlach:1993tn, Bizon:2008iz}. Since spherical symmetry excludes gravitational waves, this relaxation has so far been studied with self-gravitating massless fields as a proxy for them: scalar fields \cite{Gundlach:1993tn, Purrer:2004nq, Bizon:2008iz, Rinne:2013qc}, Yang-Mills fields \cite{Purrer:2008my, Rinne:2013qc}, wave maps \cite{Bizon:2009tr}, and Skyrme fields \cite{Zajac:2010mu}.

The same question is central for BHs. After the quasinormal ringing, a perturbed BH relaxes with a power-law tail, which at linear order is the Price tail \cite{Price:1971fb}. Fully nonlinear simulations of BH mergers now reach the tail phase and report decays that differ from Price's prediction \cite{Ma:2024hzq, DeAmicis:2024eoy}. Nonlinear (second-order) tails decaying more slowly than Price's have been found numerically \cite{Cardoso:2024jme} and predicted analytically \cite{Ling:2025wfv, Kehagias:2025xzm}. Rigorous results show that, on dynamical backgrounds and for related nonlinear models, tails can be one power slower than Price's \cite{luk2024latetimetailwaves, gajic2025linearnonlinearlatetimetails, Bizon:2009wp}. Tails are generated in the far zone, by the backscattering of outgoing radiation at large distances, where an asymptotically flat BH spacetime approaches MS. Nonlinear tails of MS are therefore also the necessary first step toward nonlinear BH tails: whatever the flat part of a BH source generates must already be present on MS.

Identifying a nonlinear tail in a simulation, and predicting it, requires answering three questions: is the observed decay really a tail, which spacetime dependence should be fitted, and where does a nonlinear tail come from? We address them directly for gravitational waves, for the relaxation of twist-free axisymmetric gravitational waves to MS \cite{Abrahams:1992ib}, using the perturbative scheme of Ref.~\cite{Rostworowski:2017ruj}; details are given in a companion paper \cite{companionPRD}. We report three results:
(i) initial data of noncompact support generate \emph{tail mimickers}, i.e., linear signals with exactly the spacetime dependence of tails;
(ii) tails are described by closed-form spacetime formulae, valid at finite distances and times, whereas asymptotic rates fitted at finite radius or finite advanced time can mislead;
(iii) on MS, the second-order source, which is also the zeroth-order-in-mass part of the far-zone second-order source of a BH, is the wave operator acting on a function local in the first-order field, up to terms that give no tail on MS. Hence all of its contributions to the tail cancel exactly, including the leading ones on which analytic predictions are based. We verify this for quadrupole ($\ell=2$) and hexadecapole ($\ell=4$) seeds and their coupling.
Consequently, at least in this sector, second-order tails of BHs are curvature effects. We confirm numerically that on MS the first nonlinear tail appears at third order.

\emph{Setup.}---We expand the metric around MS, $g_{\mu\nu}=\eta_{\mu\nu}+\sum_{i\ge1}\epsilon^i\,{}^{(i)}h_{\mu\nu}$, and decompose ${}^{(i)}h_{\mu\nu}$ into polar axisymmetric multipoles \cite{Rostworowski:2017ruj}. At each order $i$, and for each multipole $\ell\ge2$, the metric is determined, up to gauge, by a master scalar $\Phiil(t,r)$ that obeys
\begin{equation}
\Lop \Phiil := \left( \partial_t^2 - \partial_r^2 + \frac{\ell(\ell+1)}{r^2} \right) \Phiil = \Sil \,,
\label{eq:master}
\end{equation}
with a source $\Sil$ built from lower orders. The master scalar is extracted locally from the spatial metric and its first radial derivative, and it is invariant under gauge transformations of order $i$ and higher. It is the quantity that measures the tail \cite{companionPRD}. At linear order, $\Phi_\ell^{(1)}$ is a sum of outgoing and ingoing waves, determined by compactly supported profiles $f_\ell(\ub)$ and $g_\ell(\vb)$ (with $\ub=t-r$, $\vb=t+r$). By Huygens' principle, this linear field vanishes at late times. The tail is the leading late-time term of $\sum_{i>1}\epsilon^i\Phiil$.

\emph{Spacetime formulae for tails.}---For a source localized near the outgoing light cone, $\Sil(\tau,\rho)$ with $|\tau-\rho|$ small, the retarded solution of Eq.~(\ref{eq:master}) in null variables $\eta=\tau-\rho$, $\xi=\tau+\rho$ reads $\Phiil=\frac14\int d\eta\int_{t-r}^{t+r}P_\ell(\mu)\,\Sil\,d\xi$. Expanding the source in $1/\rho$, the $\xi$ integral is done in closed form \cite{Bizon:2008ew}:
\begin{align}
\int\limits_{t-r}^{t+r} \frac{P_\ell(\mu)\,d\xi}{(\xi-\eta)^{n}} ={}& (-1)^\ell \frac{2(n-2)^{\underline{\ell}}}{(2\ell+1)!!} \frac{r^{\ell+1}T^{n-\ell-2}}{(T^2-r^2)^{n-1}}
\nonumber\\
&\times {}_2F_1\!\left(\tfrac{\ell+2-n}{2},\tfrac{\ell+3-n}{2};\ell+\tfrac32;\tfrac{r^2}{T^2}\right),
\label{eq:Mn}
\end{align}
with $T=t-\eta$. The hypergeometric series terminates, so the right-hand side is a rational function of $t$ and $r$. Expanding it in $\eta$ generates the allowed spacetime forms of the tail. The remaining integral over $\eta$ supplies only constant amplitudes, which are the sole trace of the initial data. Because of the factor $(n-2)^{\underline{\ell}}$, any nonlinear tail on MS decays at least as fast as $(\vb-\ub)^{\ell+1}/(\vb\ub)^{\ell+1}$, i.e., at most one power slower than the Price tail. This is the same rate as proven for dynamical BH backgrounds, whose global profile reduces to this form in the flat limit \cite{gajic2025linearnonlinearlatetimetails}. For $\ell=2$ the first forms are
\begin{equation}
\mathcal{F}_0=\frac{(\vb-\ub)^3}{(\vb\ub)^3},\qquad
\mathcal{F}_1=\frac{(\vb-\ub)^3(\vb+\ub)}{(\vb\ub)^4},\qquad\dots
\label{eq:forms}
\end{equation}
The decays at timelike infinity ($r^3/t^6$, $r^3/t^7$) and at null infinity ($\ub^{-3}$, $\ub^{-4}$) follow immediately. The point we wish to stress is that Eqs.~(\ref{eq:Mn}) and (\ref{eq:forms}) are exact functions of $t$ and $r$, valid wherever $\ub,\vb$ are large compared with the width of the wave packet. In practice, the tail is often observed where $t/r$ or $\vb/\ub$ is only moderately large. There, asymptotic rates alone can be misleading, while the spacetime formulae can be fitted directly, with a single amplitude per form.

\emph{Tail mimickers.}---The identification of a tail requires control of the initial data. Let the linear $\ell=2$ data be time symmetric but of noncompact support, $\Phi^{(1)}_2|_{t=0}=a_2/r^2+a_3/r^3+a_4/r^4+\dots$ (generated by a seed $f_2\sim -a_2/6 -a_3/(16r)$). Their free, purely linear evolution gives, for $\ub,\vb\gg0$,
\begin{equation}
\Phi^{(1)}_2 = -\frac{a_3}{8}\,\mathcal{F}_0-\frac{a_4}{5}\,\mathcal{F}_1+\dots ,
\label{eq:mimicPhi}
\end{equation}
with exactly the spacetime dependence of tails (the $a_2$ term gives no late-time signal). For data $\partial_t\Phi^{(1)}_2|_{t=0}=a_2/r^2+a_3/r^3+\dots$ we find
\begin{align}
\Phi^{(1)}_2 ={}& a_3\!\left[\frac{(\vb+\ub)(\vb^2-8\vb\ub+\ub^2)}{16\,\vb^2(\vb-\ub)\ub^2}+\frac34\frac{\ln(\vb/\ub)}{(\vb-\ub)^2}\right]
\nonumber\\
&+\frac{a_4}{15}\mathcal{F}_0+\dots ,
\label{eq:mimicdPhi}
\end{align}
again with no contribution from $a_2$, which we have verified by direct numerical integration. Its decays, $a_3r^3/(5t^5)$ at fixed $r$ and $a_3/(16\ub^2)$ at null infinity, are two powers slower than the Price tail. At null infinity they coincide with the rate ($\ub^{-4}$ for $\Psi_4$) of the quasinormal-mode-driven second-order tail considered as a possible origin of the slow decays observed in Ref.~\cite{Ma:2024hzq}. A purely linear effect of the initial data thus mimics a nonlinear one. Equation~(\ref{eq:mimicdPhi}) also illustrates result (ii). At $\vb=200$, the asymptotic form $a_3/(16\ub^2)$ overestimates the field by a factor $1.3$ at $\ub=10$ and by a factor $15$ at $\ub=100$. Fitting power laws at finite radius or finite advanced time can therefore produce spurious exponents, whereas Eq.~(\ref{eq:mimicdPhi}) fits with one amplitude. The link between slowly decaying data and slow tails is known for linear fields \cite{Gajic:2022pst}; here, the elliptic constraints make nonlinear corrections to the data generically noncompact, so to identify an $\epsilon^i$ tail, the initial data must be precise to order $\epsilon^i$.

\begin{figure*}[t]
\centering
\begin{tabular}{cc}
\includegraphics[width=0.44\textwidth]{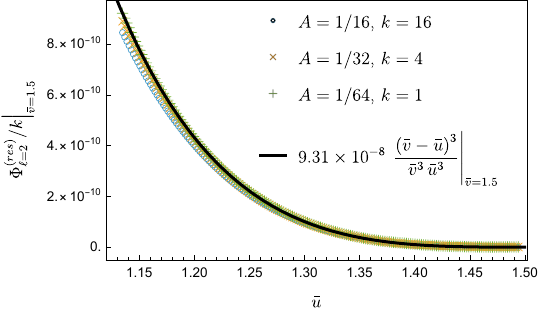} &
\includegraphics[width=0.44\textwidth]{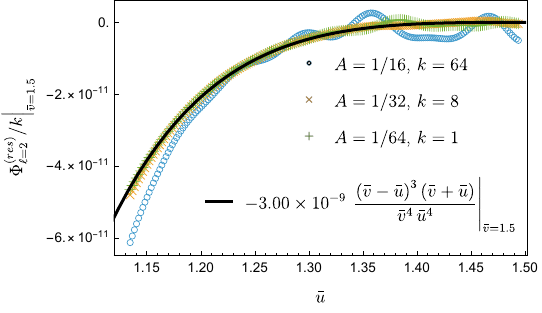}
\\[1mm]
\includegraphics[width=0.44\textwidth]{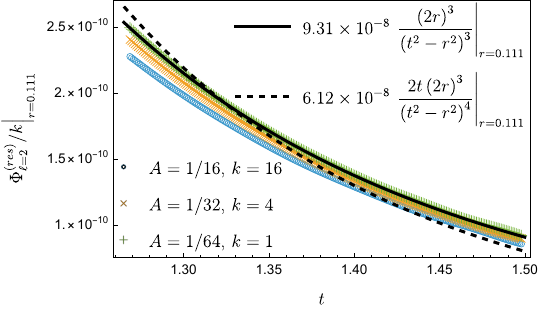} &
\includegraphics[width=0.44\textwidth]{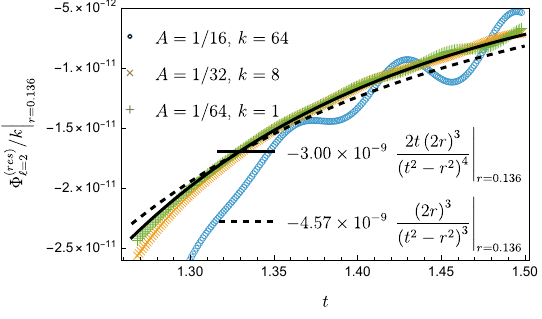}
\end{tabular}
\caption{Residual $\Phires$ for Brill-type data with a quadrupole seed, $f_2(z)=\sigma^4\frac{d}{dz}e^{-(z/\sigma)^2}$, $\sigma=1/4$, and three amplitudes $A=1/64,1/32,1/16$ (rescaled by $k$ to display the order of the effect). The data are first-order precise (left) or third-order precise (right), and $\Phires$ is shown along $\ub$ at fixed $\vb=1.5$ (top; proxy for null infinity) and along $t$ at fixed small $r$ (bottom; proxy for timelike infinity). Left: an $\epsilon^2$ signal, quantitatively explained as the tail mimicker (\ref{eq:mimicPhi}) of the noncompact $\mathcal{O}(\epsilon^2)$ residual on the initial slice. Right: an $\epsilon^3$ signal, the genuine third-order tail, described by the one-parameter form $c_1\mathcal{F}_1$. It is fitted along $\ub$ (top) and plotted without refitting along $t$ (bottom). The bottom panels also show the alternative forms fitted along $\ub$ ($\mathcal{F}_1$ on the left, $\mathcal{F}_0$ on the right), which are disfavored at fixed $r$.}
\label{fig:tails}
\end{figure*}

\emph{Numerical evidence.}---We evolve Brill-type initial data with a quadrupole seed in the fully nonlinear Einstein equations, within the ansatz of Ref.~\cite{Abrahams:1992ib}, using a fully constrained maximal-slicing code \cite{companionPRD,Rostworowski:2025hvj}. We extract the residual $\Phires=\Phi_2^{(\mathrm{num})}-\epsilon\,\Phi^{(1)}_2$ (Fig.~\ref{fig:tails}). For first-order precise data, the residual at late times scales as $\epsilon^2$. This is not a tail: the fitted decay of $\Phires$ on the initial slice, $a_2/r^2+a_3/r^3+\dots$ with $a_3=-7.73\times10^{-7}$, predicts through Eq.~(\ref{eq:mimicPhi}) the late-time amplitude $9.66\times10^{-8}$ of $\mathcal{F}_0$, in agreement with the fitted $9.31\times10^{-8}$. Constructing third-order precise data \cite{companionPRD} pushes the initial residual to $\mathcal{O}(\epsilon^4)$. The late-time signal then scales as $\epsilon^3$: this is the genuine nonlinear tail. It is described by the single form $c_1\mathcal{F}_1$, fitted along $\ub$ at fixed $\vb$ and confirmed, without refitting, along $t$ at fixed $r$. The alternative form $\mathcal{F}_0$, which fits the null data almost equally well, is disfavored at fixed $r$. This is a direct use of the spacetime formulae. Our evolutions end at $t\approx6\sigma$, where the subleading forms are not negligible, so $c_1$ is an effective amplitude. A first-principles prediction of $c_1$ is possible, but its numerical verification requires longer (e.g., hyperboloidal \cite{Zenginoglu:2007jw}) evolutions; we leave it to future work.

\emph{The flat second-order source gives no tail.}---Why is there no $\epsilon^2$ tail? Let only $\Phi^{(1)}_2$, with an arbitrary profile $f\equiv f_2$, be excited at first order. At second order, sources $\Stwol$ with $\ell=0,2,4$ appear \cite{companionPRD}. Inserted into Eqs.~(\ref{eq:Mn}) and (\ref{eq:forms}), the leading terms of $\mathcal{S}^{(2)}_2$ give a vanishing coefficient of $\mathcal{F}_0$, and the two contributions to $\mathcal{F}_1$, each equal to $\mp\frac{36}{5}\int (f')^2d\eta$, cancel exactly. The same happens for every further form. The reason is structural. For any $F_k$ of compact support,
\begin{equation}
\Lop\!\left[\frac{F_k(\ub)}{r^k}\right] = -\frac{2kF_k'(\ub)}{r^{k+1}} + \frac{[\ell(\ell+1)-k(k+1)]F_k(\ub)}{r^{k+2}} \,,
\label{eq:LofF}
\end{equation}
and the contributions of the two terms to the tail cancel for every spacetime form. After one integration by parts in $\eta$, this is equivalent to the identity
\begin{equation}
k\,\partial_T M_{k+1}=[\ell(\ell+1)-k(k+1)]\,M_{k+2},
\label{eq:Mid}
\end{equation}
where $M_n(T,r)$ is the right-hand side of Eq.~(\ref{eq:Mn}). It is a standard contiguous relation of ${}_2F_1$ \cite{NIST:DLMF}, and it also follows from the Legendre equation \cite{companionPRD}. The second-order sources have precisely this form:
\begin{align}
\mathcal{S}^{(2)}_2 &= \frac{s_2(\ub)}{r^2} + \frac{s_3(\ub)}{r^3} + \mathcal{L}_2\!\left[F^{(2)}\right] ,
\nonumber\\
\mathcal{S}^{(2)}_4 &= \sum_{n=2}^{5}\frac{\tilde{s}_n(\ub)}{r^n} + \mathcal{L}_4\!\left[F^{(4)}\right] ,
\label{eq:SisLF}
\end{align}
with, for $\ell=2$,
\begin{align}
F^{(2)} ={}& -\frac{3\left(43 f'^2+19ff''+4f^{(-1)}f'''\right)}{28\,r^3}
\nonumber\\
&- \frac{6\left(7ff'+f^{(-1)}f''\right)}{7\,r^4}-\frac{9\left(5f^2+6f^{(-1)}f'\right)}{14\,r^5}
\nonumber\\
&-\frac{9ff^{(-1)}}{r^6}-\frac{9\left(f^{(-1)}\right)^2}{2\,r^7},
\label{eq:F2}
\end{align}
and, for $\ell=4$,
\begin{align}
F^{(4)} ={}& -\frac{9\left(8f^2-3f^{(-1)}f'\right)}{350\,r^5}-\frac{9ff^{(-1)}}{10\,r^6}-\frac{9\left(f^{(-1)}\right)^2}{20\,r^7}.
\label{eq:F4}
\end{align}
Here $f^{(-1)}$ is the primitive of $f$, compactly supported if $\int f\,dz=0$ (otherwise, only static terms quadratic in $f^{(-1)}$ remain, which give at most a mimicker $\propto r^3/t^{10}$ \cite{companionPRD}). The terms $s_n/r^n$ and $\tilde{s}_n/r^n$, with $n\le\ell+1$, give no tail on MS, and $F^{(\ell)}$ is local, so it vanishes behind the wave packet. Hence the second-order tail vanishes identically, for an arbitrary profile. The same structure holds for a hexadecapole ($\ell=4$) seed and for a mixed $(\ell=2)+(\ell=4)$ seed, for all multipoles $\ell=2,\dots,8$ generated at second order \cite{companionPRD}.

\emph{Consequences for black holes.}---In the far zone, the second-order source of an asymptotically flat BH spacetime reduces at zeroth order in the mass $M$ to the source of MS, for an arbitrary outgoing first-order profile (here, in the twist-free axisymmetric sector). Its tail contributions therefore cancel there too, and any second-order BH tail must be generated by curvature, with an amplitude of first order in the mass, $\mathcal{O}(\epsilon^2M)$, which vanishes in the flat-space limit. Natural candidates are the terms $s_n/r^n$ and $\tilde{s}_n/r^n$ of Eq.~(\ref{eq:SisLF}), inert on MS but not under scattering by the long-range potential. This is consistent with the second-order tail found numerically for the $\ell=4$ mode generated by two $\ell=2$ modes, $t^{-10}$ instead of the Price $t^{-11}$ \cite{Cardoso:2024jme}: one power slower than Price, as in the flat-limit bound above. It is also consistent with Ref.~\cite{Ling:2025wfv}: for sources decaying as $r^{-\beta}$ with $2\le\beta\le\ell+1$, the flat integral vanishes (the factor $(n-2)^{\underline{\ell}}$), and the $t^{-(2\ell+2)}$ tail arises through the relation between $r$ and the tortoise coordinate, i.e., through the mass. Two lessons follow. First, amplitudes estimated from the leading flat-space terms of the source are unreliable, since all such terms cancel against subleading ones. Second, rates should be compared on the gauge-invariant master scalar. For it, the integral of Ref.~\cite{Kehagias:2025xzm} gives $r^{\ell+1}/t^{2\ell+2}$, as above; their $t^{-(2\ell+1)}$ results from a time integral to an asymptotically flat metric component, which shifts the exponent by one. The nonlinear (Christodoulou) memory, also of order $\epsilon^2$, is not a tail either: it is a permanent offset of the strain at null infinity, which enters through terms quadratic in the first-order field relating the strain to ${}^{(2)}\Phi_\ell$, whereas the far-zone part of ${}^{(2)}\Phi_\ell$ at null infinity is a total time derivative and carries no memory.

Order counting suggests two one-power-slower contributions on a BH: one of order $\epsilon^2 M$, from the quadratic source scattered by curvature, and $\mathcal{O}(\epsilon^3)$, from first-order waves propagating on the background whose Bondi mass changes by the radiated energy, the dynamical-background mechanism of Refs.~\cite{luk2024latetimetailwaves, gajic2025linearnonlinearlatetimetails}. On MS, where the mass is itself of order $\epsilon^2$, the first is pushed to $\mathcal{O}(\epsilon^4)$ or higher, and the second is our third-order tail. Computing the curvature-induced second-order tail perturbatively in $M$ (a Born series), within the perturbative scheme of Ref.~\cite{Rostworowski:2017ruj}, is the natural next step. Independently of it, the two methodological messages apply to BH simulations as they stand: a nonlinear tail can be identified only with initial data precise to the corresponding order, and only by its full spacetime dependence.

\begin{acknowledgments}
The author thanks Oleg Evnin for stimulating discussions that were crucial for identifying tail mimickers. Claude (an AI model developed by Anthropic) found the structure (\ref{eq:SisLF}) of the second-order sources; the proofs of the identity (\ref{eq:Mid}) emerged from a detailed discussion between the author and Claude, prompted by the author's critical reading of an earlier, heuristic argument. Claude was also used for independent symbolic and numerical checks and for drafting and editing the text. The author takes full responsibility for the content of this Letter and for any remaining mistakes. This work was supported by the National Science Centre Grant No. 2017/26/A/ST2/00530.
\end{acknowledgments}

\bibliography{letter}

\end{document}